\documentclass[10pt,letterpaper,twocolumn]{article}
\usepackage[margin=0.75in]{geometry}

\usepackage{cite}
\usepackage{amsmath,amssymb,amsfonts}
\usepackage{algorithmic}
\usepackage{graphicx}
\usepackage{textcomp}
\usepackage[table]{xcolor}
\usepackage{xspace}
\usepackage{listings}
\usepackage{url}
\usepackage[hyperfootnotes=false]{hyperref}
\def\BibTeX{{\rm B\kern-.05em{\sc i\kern-.025em b}\kern-.08em
    T\kern-.1667em\lower.7ex\hbox{E}\kern-.125emX}}

\newcommand{\OpenStack}{OpenStack\xspace}
\newcommand{\toolname}{our approach\xspace}

\usepackage{wasysym}
\usepackage{tikz}
\usepackage{tikzpeople}
\usetikzlibrary{positioning}
\usetikzlibrary{calc}
\tikzset{
  part/.style={
    rectangle,
    rounded corners,
    text centered,
    minimum height=0.75cm,
    minimum width=2.4cm,
    draw=black, very thick
  }
}

\tikzset{
  base/.is choice,
  base/top/.code={\let\vbox\vtop},
  base/bottom/.code={\def\pgfutil@minipage[t]{\minipage[b]}},
}

\tikzset{
  tikz-doc/.style={
    draw,
    thick,
    align=center,
    color=black,
    shape=pgf-document,
    minimum width=15mm,
    minimum height=20mm,
  }
}

\makeatletter
\pgfdeclareshape{pgf-document}{%
    \inheritsavedanchors[from=rectangle] 
    \inheritanchorborder[from=rectangle]
    \inheritanchor[from=rectangle]{center}
    \inheritanchor[from=rectangle]{north}
    \inheritanchor[from=rectangle]{south}
    \inheritanchor[from=rectangle]{west}
    \inheritanchor[from=rectangle]{east}
    \backgroundpath{
        \southwest \pgf@xa=\pgf@x \pgf@ya=\pgf@y
        \northeast \pgf@xb=\pgf@x \pgf@yb=\pgf@y
        \def\hangout{5pt}
        \pgf@xc=\pgf@xb \advance\pgf@xc by-\hangout 
        \pgf@yc=\pgf@yb \advance\pgf@yc by-\hangout
        \pgfpathmoveto{\pgfpoint{\pgf@xa}{\pgf@ya}}
        \pgfpathlineto{\pgfpoint{\pgf@xa}{\pgf@yb}}
        \pgfpathlineto{\pgfpoint{\pgf@xc}{\pgf@yb}}
        \pgfpathlineto{\pgfpoint{\pgf@xb}{\pgf@yc}}
        \pgfpathlineto{\pgfpoint{\pgf@xb}{\pgf@ya}}
        \pgfpathclose
        \pgfpathmoveto{\pgfpoint{\pgf@xc}{\pgf@yb}}
        \pgfpathlineto{\pgfpoint{\pgf@xc}{\pgf@yc}}
        \pgfpathlineto{\pgfpoint{\pgf@xb}{\pgf@yc}}
        \pgfpathlineto{\pgfpoint{\pgf@xc}{\pgf@yc}}
        \pgfpathclose
        \pgfmathsetmacro{\step}{round(abs(\pgf@yb-\pgf@ya)/8)}
        \pgfmathsetmacro{\lines}{round(abs(\pgf@yb-\pgf@ya)/\step)-1}
        \foreach \y in {3,...,\lines}{%
der             \pgfpathmoveto{\pgfpoint{\pgf@xa+\step*1pt+\hangout}{\pgf@yb-\y*\step*1pt}}
            \pgfpathlineto{\pgfpoint{\pgf@xc-\step*1pt}{\pgf@yb-\y*\step*1pt}}
        }%
    }%
}%
\makeatother

\begin{document}

\title{Efficient Software Security Evaluation: \\A Human-in-the-Loop Approach\textsuperscript{1,2}
}

\author{Christian Banse, Immanuel Kunz, Alexander Küchler, Leutrim Shala, Konrad Weiss, Maximilian Kaul\\
\textit{Fraunhofer AISEC}\\
Garching b. München, Germany}

\date{}

\renewcommand{\thefootnote}{\arabic{footnote}}
\maketitle
\footnotetext[1]{This manuscript has been accepted for publication in the Proceedings of the IEEE International Conference on Software Testing, Verification and Validation Workshops (ICSTW 2026). The final published version is available via IEEE Xplore: \url{https://doi.org/10.1109/ICSTW72326.2026.00037}.}
\footnotetext[2]{This work has received funding from the European Union’s Horizon Europe Innovation programme under grant no. 101120688 and the German Federal Office for Information Security.}\begin{abstract}
The security of complex software projects is influenced by many factors, such as code quality, system configurations, and their supply chain ecosystem, including review processes and CI/CD security. This paper addresses the challenges associated with evaluating the security posture of such projects, particularly in regulated evaluation processes, such as Common Criteria. We highlight the necessity of effectively integrating automated tooling with manual preparation and interpretation of results and therefore consider our methodology to follow a \textit{human-in-the-loop} approach.

Our methodology makes requirements, security assumptions, and residual risks explicit, and thus enables a precise and well-informed assessment of large-scale software projects. To that end, we integrate static code analysis with supply chain ecosystem indicators, facilitating a comprehensive assessment. We present a novel evaluation workflow designed to streamline this integration, alongside a tool that leverages a code property graph library to assess security properties while allowing human auditors to verify assumptions explicitly.
Through a sample analysis of \OpenStack{}, a large-scale open-source software system, we demonstrate the capability of our approach, creating a more precise and efficient security evaluation.
\end{abstract}


\section{Introduction}
Deploying and using software products in sensitive areas, such as governmental contracts or public administration, often requires an extensive security assessment of said product. Companies as well as public agencies often employ tedious security evaluation processes, for example following Common Criteria (CC) that shall determine if a system with a specific set of components and configurations can be considered sufficiently secure. At the same time, such an evaluation should be executed for every change in the project. These processes are thus not only effortful but also show a low reproducibility since they have to be done mostly manually today. As projects become larger, the effort of security assessments increases. 

Even with advancements in automation, evaluating security properties of large-scale projects remains a complex challenge. On one level, this includes the code itself, the system design and its protection mechanisms. On a second level, this includes the supply chain ecosystem which comprises the review process, CI/CD security, as well as third-party dependencies. Moreover, many security properties cannot be assessed completely automatically, but require human assessment. Furthermore, every automated tool runs on a set of assumptions that need to be made explicit for human auditors when making a judgment about the project's security posture. 



Existing approaches focus on finding vulnerabilities using automatic tools~\cite{ristov2014security}, analyzing past vulnerabilities manually~\cite{elia2017analysis}, or developing security solutions~\cite{krishnan2023openstackdp} and benchmarks~\cite{anisetti2017security}—rather than balancing automated tooling with manual verification and refinement for effective, reusable security analysis. While AI is often proposed \cite{xiaomeng2018cpgva,ganz2021}, its lack of transparency and, in the case of LLMs, non-determinism make its use questionable, especially since public authority processes typically require reproducible and deterministic results.

In this paper, we present a fast and efficient methodology for verifying security requirements in large-scale software projects. We use static code analysis based on code property graphs \cite{yamaguchi2014modeling,weiss2022languageindependent} and supply chain ecosystem indicators in our method and we effectively integrate automated tooling with human verification and interpretation\footnote{We release all code on GitHub under the Apache 2.0 license: \url{https://github.com/Fraunhofer-AISEC/codyze-evaluator}}.
This way, our method aims at providing a comprehensive basis for decision making when evaluating the security posture of a software project. To demonstrate the effectiveness of our approach, we conduct an example evaluation of the open-source software project \OpenStack{}. Our contributions can be summarized as follows:
\begin{itemize}
    \item We design an evaluation workflow that presents an effective and efficient integration of static code analysis with manual verification and interpretation.
    \item We design and implement a tool-based approach based on an existing code property graph library which can check many security properties out of the box and explicitly lets a human in the loop verify security assumptions.
    \item We execute a preliminary security evaluation on a sample \OpenStack{} instance which demonstrates the efficiency and effectiveness of the proposed method by finding violations of security properties in the code base.
\end{itemize}

\section{Background}

\subsection{Code Property Graphs}
Code Property Graphs (CPG) \cite{yamaguchi2014modeling} enable security analysis of large code bases while abstracting from language-specific syntax. A CPG is a super-graph that combines established program analysis concepts such as abstract syntax trees (AST) and data flow graphs (DFG). This integration improves analysis precision by minimizing information loss \cite{yamaguchi2014modeling} while avoiding syntax-dependent analyses. As a result, multiple CPG implementations \cite{weiss2022languageindependent, yamaguchi2014modeling, xiaomeng2018cpgva, keirsgieter2020graft} and extensions e.g. for cloud infrastructures \cite{banse2021cloud}, quantum programs \cite{kaul2023a}, and low-level code representations \cite{kuechler2022representing} have been developed.

\subsection{Common Criteria Evaluation}
The Common Criteria (CC) provide a standardized framework for evaluating the security of digital products. Depending on the evaluation assurance level (EAL), the evidence provided by the developers requires a different level of detail. The CC is clustered in different categories of evidences. The Security Target (ST) describes the functionality of the Target of Evaluation (TOE) and sets it into its context, provides meta-information, targets a specific EAL and a protection profile. It defines the security problem in terms of threats, assumptions and organizational policies, describes the objectives of the TOE, its environment and how they address the security problem. The ST further summarizes the security functions (SF), and security functional requirements (SFRs). The CC further requires a thorough description of architectural design, external interfaces, its implementation, describe its lifecycle, versioning system, dependencies, delivery methods, among others. 
Most of the evidence is provided as documents which are manually written and require a manual evaluation process with limited automation. The time-consuming evaluation process and high amount of manually provided documentation make the CC tedious to assess the security of software systems with a high degree of complexity and modularity as it is barely possible to provide the required documentation in a similar pace as the development and release cycles. 



\section{Designing a Human-in-the-Loop Approach}

We propose a human-in-the-loop (HITL) approach to security evaluation. Requirements were iteratively elicited with relevant stakeholders, such as experts in the field of tooling as well as experts in security evaluation processes.

%
\label{sec:goals}

\paragraph{Whole-System Analysis (RQ1)} Modern software is often built using individual components which interact with each other through well-defined interfaces. This calls for an analysis and evaluation of the whole system spanning multiple such components and their supply chain. This design is often chosen to allow for modularity and a high degree of configurability of the system, but it challenges analysis tools as they must be able to scale to large-scale and highly modular software systems. Tools must ``understand'' the system's interfaces and configuration options because these impact the features and implementation details of the system. Most existing analysis tools fall short of analyzing whole software systems but can only analyze monolithic code parts. 

\paragraph{Efficiency (RQ2)}
Large software projects usually provide several releases throughout a year, which could contain significant changes. This makes traditional security evaluations inadequate as they scale poorly and require significant manual efforts.
The method thus requires a high degree of automation and integration with remaining manual evaluation steps.


\paragraph{Reproducibility and Traceability (RQ3)}
The results of the approach must be reproducible, i.e., if executing an analysis in the same configuration on the same product (version), it should always return the same results. This also applies partially to manual assessment steps in a way that their execution steps and results should to be documented in a format that is machine-readable and can be integrated to the final result in a deterministic way. Finally, the tool must produce traceable outputs that allow auditors to verify findings.

\paragraph{Generalizability and Customizability (RQ4)}
Software can evolve quickly over time. These changes can include replacing frameworks and libraries, adding or removing features and interfaces, among others. Due to the modular design, it is also possible to find systems which use different programming languages across their components. To provide the ability to react to such a demanding ecosystem, an analysis should not be limited to a single technology but should provide high generalizabilty to different software systems. The approach must be customizable and adaptable to various use cases, for example for the analysis of new programming languages, protocols, architectures, and other peculiarities.


\begin{figure}[htpb]
  \centering
  \includegraphics[width=0.95\linewidth,trim=15 15 15 15]{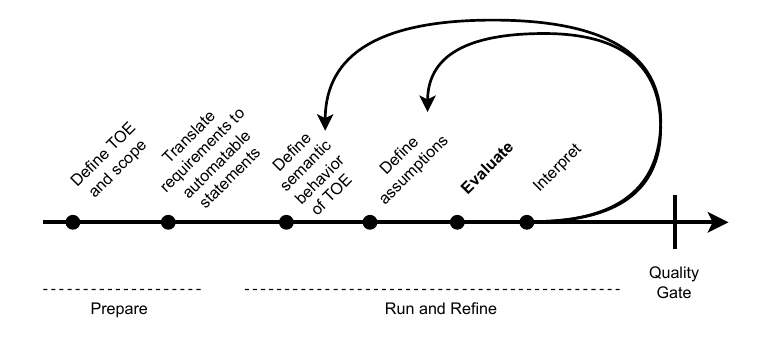}
\caption{Overview of the analysis workflow, starting with the scope definition, requirement automation, leading into an iterative analysis of the program. The analysis is concluded once the results reach a pre-defined quality gate.} \label{fig:iterative}
\end{figure}

Considering the design requirements, the following steps illustrate our iterative security evaluation workflow (see Figure~\ref{fig:iterative}) and how it can be used according to CC.
\subsubsection{Prepare} This initial step comprises the preparation of the TOE as well as the translation of requirements to executable queries.  We propose the usage of a domain-specific language (DSL) to enable a machine-readable representation.

{
\setlength{\parindent}{0pt}

\paragraph{Define TOE and Scope} First, the Target of Evaluation (TOE) and its scope needs to be described.  This includes all modules and components of the system, including third-party, as well as definitions of interfaces to other systems. Also the security target, which describes any security properties and security functional requirements, needs to be defined. Lastly, the analysis can be further scoped, e.g., to exclude certain aspects such as code only used for testing.  


\paragraph{Translate Requirements}

Because our aim is to employ automation where it is possible and meaningful, we translate any security properties and requirements into executable statements. First, all requirements are defined, including their meta-data such as name, description or category. Second, each requirement calls a pre-defined set of functions that demonstrate their fulfillment, which can combined with a set of logical operators (AND, OR, XOR). Each function needs to deterministically return whether the claims in the requirement hold given the set of input (the TOE). Additionally, a confidence value is returned, that is affected by any (explicit) assumptions made during the evaluation.  
}

\subsubsection{Run and Refine}

{
\setlength{\parindent}{0pt}

Once the two pre-requisite preparation steps are executed, the iterative analysis begins. In this phase several steps are executed, interpreted by a human and adjusted, if need be. Once the results reach a certain, pre-defined quality gate, the analysis is concluded and its result is regarded as final. Definition and judgment of the quality gate should done by 
who ultimately is accountable for the final result.

\paragraph{Define Semantic Behavior}

The program logic is generalized into abstract \textit{Concepts} and \textit{Operations}, whose existence and properties can provide evidence for the fulfillment of requirements. Examples include HTTP operations, database operations or encryption operations (see Section~\ref{sec:concepts}). A complete automated analysis of the semantics is still difficult because of the large amount of different technologies used in modern software. Therefore, the human is once again \textit{kept in the loop}. An expert can manually specify that certain regions of a code represent certain semantic concepts, such as a \textit{secret}. 

\paragraph{Define Assumptions}

During each evaluation, several assumptions are made by (human) evaluators as well as (software) tools. To provide traceability and reproducibility of results, it is important to make these assumptions explicit. This is done by specifying them in a machine-readable format by the evaluator. Any analysis tools must also offer support for the management of assumptions made by them. This is especially important for tools employing static code analysis, as they always require an approximation or model of the actual source code that is bound by restrictions or assumptions.

\paragraph{Evaluate and Interpret}

In this step, manual and automated analyses are conducted. The results of manual assessments need to be properly serialized so that they can be parsed by the system. Configuration about the scope and TOE defined in the set-up phase are forwarded to the tools. Automated tools, e.g., a static code analysis tool, must provide a deterministic result given the same input.
}

\section{Leveraging Graph-based Analysis}

We propose to leverage static analysis for those aspects of the evaluation that we aim to automate. Dynamic analysis can only provide evidence for single execution paths but is generally not able to explore all permutations and options and thus cannot provide generalizable results. Static analysis, in turn, allows to do so if we aim at a sound analysis of the system; albeit with approximations made during the analysis to account for the worst case and highlight all possible violations.

\begin{figure}[htpb]
  \centering
  \includegraphics[width=\linewidth,trim=17 17 17 17]{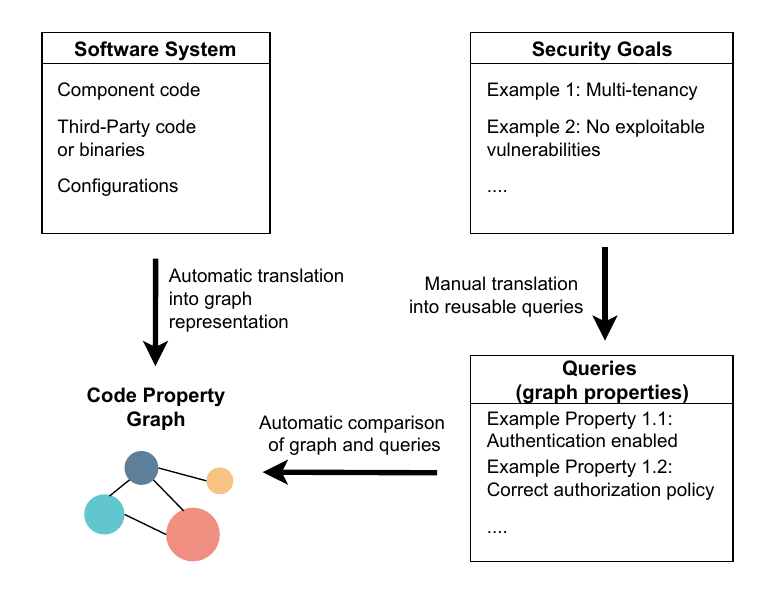}  
\caption{Overview of the approach: On the left, the software system is translated into a CPG; On the right, security goals are defined and translated into queries which represent desired properties of the graph and check their fulfillment.} \label{fig:method-overview}
\end{figure}

\subsection{Analysis System Overview}

Figure~\ref{fig:method-overview} shows a high-level overview of our  approach to analyze a system according to specific security goals. The target system itself is usually comprised of multiple components -- of which source code is available to analyze. We build upon the Code Property Graph of the \textit{cpg}\footnote{\url{https://github.com/Fraunhofer-AISEC/cpg}} project, which provides coverage of multiple programming languages. It does so by providing a language-agnostic representation of an analyzed computer program. In addition, the analyses are customizable, and the whole framework is extensible.
If third-party source-code is unavailable, we can leverage the LLVM-IR frontend of cpg to analyze binary files. Lastly, the security of software products often depends on the actual configurations used for deployment which we account for by including them in the analysis process.

Security goals need to be established for each concrete analysis and are partly dependent on the TOE as well its use case scenario. For example, for Cloud systems such as \OpenStack{} (see our case study in Section~\ref{sec:evaluation}), one of the core security goals would be proper implementation of the \textit{Multi-Tenancy} principle. Whereas all software products in general should contain no exploitable vulnerabilities. In a next step, queries need to be derived from the each requirement. Queries are executable functions that demonstrate the fulfillment of a requirement. They traverse the graph and provide an assertion about the existence (or non-existence) of certain nodes, edges or properties. For example, a query might assert that there exists a data-flow from a variable which is considered secret to a function call that de-allocates memory. The translation step from requirements to queries needs to be done manually, however if the queries are written in a generalizable way, a catalog of queries can be established and re-used.

\subsection{Modeling Program Semantics}
\label{sec:concepts}

To further the re-usability of queries, we introduce so-called \textit{Concepts} and \textit{Operations}. They can be used to provide an additional overlay graph on top of the existing code property graph. The idea of this overlay is to provide a semantic abstraction over the original program logic. A \textit{Concept} can represent semantic information about a piece of code, e.g. a variable, literal value, or similar but it does not necessarily represent an action of the code. In contrast, an \textit{Operation} is always associated with a certain action or behavior which will transform the program's state if it is executed. We use this to model several semantics related to topics that are of interest for a  security evaluation, such as logging, dynamic memory allocation or encryption. This has two major advantages: first, it allows an easier adaptation of existing descriptions of security requirements used in the Common Criteria (mainly SF and SFR) to the model of the TOE which we analyze and reason about. Second, it enables formulating technology-independent requirements and queries which can be re-used across different evaluations, yet still are suitable for an automated analysis.

While \textit{Concept}s and \textit{Operation}s themselves are technology- and framework-independent, associating them with the source code requires detailed knowledge about the frameworks or technologies used by the program. The logic to tag the program with this semantic information can, however, be used across different evaluations if the respective TOEs use the same frameworks or technologies. In contrast, existing tools typically allow reasoning for a specific technology or framework but do not provide a common interface across multiple technologies. Applications of this technique include the identification of the TOE's interfaces or cryptographic functionality. In existing evaluation frameworks, interfaces must be documented extensively which leads to manual efforts. By automatically identifying the TOE's interfaces, the documentation could be generated automatically or a text-based documentation thereof may be obsolete.
Cryptographic functionality, in turn, is documented in the SF and SFR which means that our approach could semi-automatically evaluate if these are in-fact implemented by the TOE once matching concepts are deduced from this documentation. As the SF and SFR follow a somewhat standardized pattern, the created concepts can likely be reused across evaluations even of different products.

\subsection{Whole-System Analysis}
\label{sec:whole-system}

Modern software systems are usually composed of multiple components interacting with each other through well-defined interfaces. Each component may be heavily configurable to customize it for the needs of as many applications as possible. To understand if a TOE consisting of multiple such components interacting with each other fulfills its security claims, it is necessary to analyze the whole system instead of only individual components. To enable this, we can exploit the semantic information encoded in the \textit{Concept}s and \textit{Operation}s as follows: For each way in which the TOE exposes an external or internal interface, we create a matching \textit{Concept} which describes the nature of this interface, how it receives and returns data, as well as possible extensions for specific information and operations this interface can offer. The opposite side calling the interface is modeled as an \textit{Operation} which passes data to the interface, receives its return values, and can contain specific information, too. An example for a concept representing an interface is an \texttt{HttpEndpoint} which holds the specific information for its URL and the HTTP method, among others. The client-side part is a \texttt{HttpRequest} operation which holds information on a URL, the HTTP method it uses and several ways to pass data in the request.

\subsection{Assumptions}
\label{sec:assumptions}

Our approach implies trade-offs between precision and soundness of the analysis opposed to its runtime. To make this visible to the human evaluators, we introduce \textit{Assumptions}. Whenever we cannot be certain that a result is precise or sound (depending on what is required), an additional \texttt{Assumption} node is added to the graph. These assumptions can be tied to the nodes and edges of the graph, as well as structures for query analysis, e.g., query trees\footnote{A \texttt{QueryTree} is an internal data structure in the cpg project that stores parts of a query result in a tree structure.}. Each assumption provides the evaluator with context of why it has been made and how it can be validated. It provides an explanatory assumption message and identifies with a code location or query path. The assumption type helps with categorization and is selected from an extensive list that reflects the reasons for making them.

During the evaluation process, a human evaluator assesses if an assumption affecting a requirement can be accepted, must be rejected or cannot be decided upon. This status can be set based on a unique identifier or based on a predicate describing the assumption.
The status affects the final evaluation result. For each requirement, \toolname{} emits not only a boolean value if the requirement holds or not, but also if the assumptions affecting the result have been decided upon and have been accepted or rejected. We define a propagation logic for the effects of accepted or rejected assumptions. As an example, we assume that we have two query trees that contribute the requirement with boolean value \texttt{true}, one of which is accepted and one is undecided. If we connect these trees via the operation \texttt{and}, the result is also undecided, whereas the operation \texttt{or} would result in an accepted result.

By highlighting and providing the option to explicitly accept or reject the assumptions made by \toolname{}, the results of the evaluation are more trustworthy to the user. Instead of skimming over several analysis results to filter for false and true positives the evaluator can decide upon a single result that causes these inaccuracies. Furthermore, this allows reacting to different depths of the analysis, which is similar to choosing the EAL within CC. Note that assumptions can also be added manually by the evaluator, e.g. when a global assumption is supposed to be encoded in the graph. For instance, one might add the assumption that third-party library code is considered secure and is therefore not analyzed. 


\subsection{Integration of Manual Results and Final Design}
While a high degree of automation of the evaluation process is desirable, it is not possible to automate every decision or check. Thus, our approach allows the user to perform manual evaluations of certain aspects and encode them alongside the automated results. These verdicts can then be combined, or they can remain as a standalone requirement verification.

The human evaluator should also investigate violations to the automatically assessed rules. This requires analyzing \texttt{QueryTree} objects which lead to failing requirements. Since each of the trees contains rich information on which nodes have been considered to conclude the result, the evaluator can directly verify the code locations. If the manual evaluation leads to the conclusion that the finding is incorrect, the result of any sub-tree can be manually overwritten based on a predicate matching the tree and the query's name, or based on an identifier of the tree. In subsequent runs of the analysis, this manual override will be taken into consideration.

\begin{figure}[htpb]
  \centering
  \includegraphics[width=\linewidth]{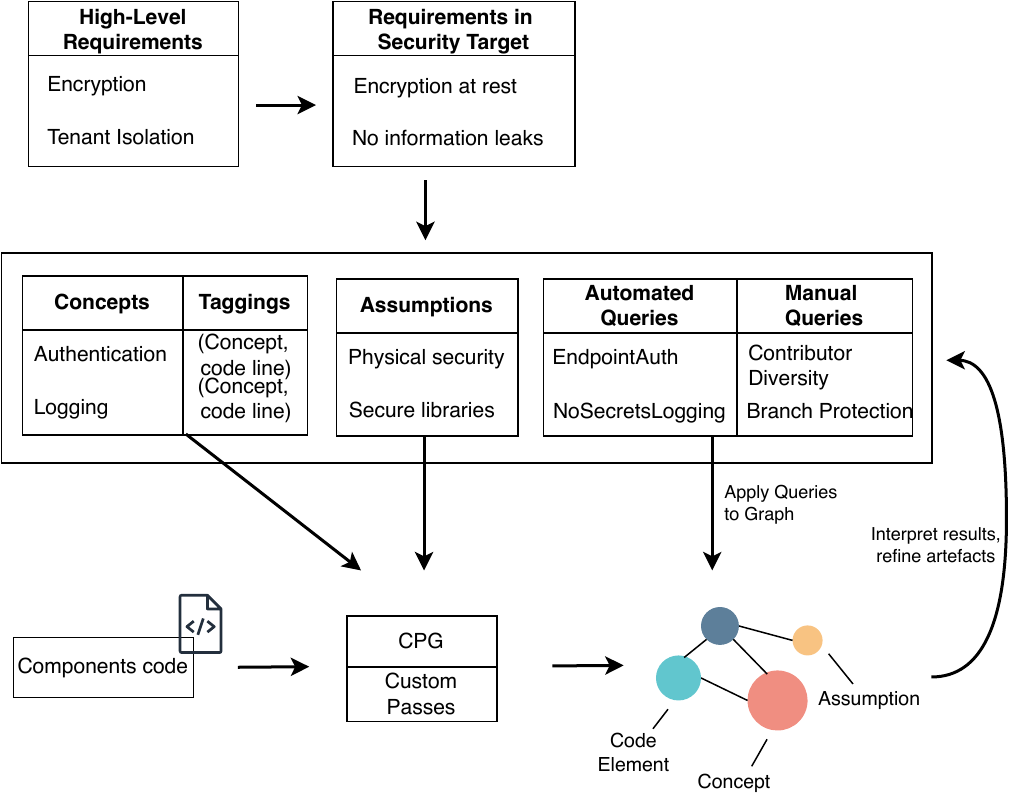}
\caption{Overview of the final design, integrating the idea of concepts, assumptions, automated queries and manual assessments into the graph.} \label{fig:workflow}
\end{figure}

Figure~\ref{fig:workflow} shows an overview of the final integrated design. 
Internally, \toolname{} first generates the CPG representing the TOE's source code of all components, the configuration, and third party code. This representation is enriched with behavioral tags represented by \textit{Concept}s and \textit{Operation}s. We then evaluate whether the provided security claims hold for the TOE. If these can be specified as a query on the CPG and the program behavior, this is conducted automatically. If they require a manual evaluation, it looks up existing verdicts provided by the evaluator, or, if no matching verdict for the respective claim exists, \toolname{} will add a failure to validate this claim to the report. Only if all claims were fulfilled and could be verified, the report will state compliance of the TOE with the given security claims.

As it is unlikely that the analysis is completely error-free and can be conducted in a fully automated way, the evaluator-in-the-loop has two main tasks: Checking if claims which require manual assessment hold for the TOE and validating if assumptions taken by \toolname{} during the analysis are valid for the given TOE. The latter is important to provide a high confidence in the results even if \toolname{}, just like any other automatic analysis tool, has to make some assumptions to account for the trade-off between a scalable and a precise analysis (see Section~\ref{sec:assumptions}).



\section{Case Study: Evaluation of \OpenStack{}}
\label{sec:evaluation}

{
\newcolumntype{P}[1]{>{\raggedright\arraybackslash}p{#1}}
\renewcommand{\arraystretch}{0.95} 
\setlength{\tabcolsep}{2.5pt} 

\footnotesize
\begin{table*}
    \centering
    \caption{Overview of the requirements and their results\\ (\Circle~= Not Fulfilled
    \CIRCLE~= Fulfilled
    \Square~= Undecided
    \leftturn~= Rejected)}
    \label{tab:results}
    \begin{tabular}{| P{0.17\textwidth} | p{0.74\textwidth} | >{\centering\arraybackslash}p{0.07\textwidth} |}\hline
      \textbf{Requirmt.} & \textbf{Description and Parametrization} & \textbf{Rslt.} \\\hline
      \rowcolor{lightgray} \multicolumn{3}{| c |}{ General Requirements } \\\hline
      Apply Restrictive File Permissions & \textbf{Rule:} Restrictive file permissions are applied when writing files. The requirement was derived from \OpenStack{}'s security guidelines. \textbf{Parameters:} Only if secret data is written to the file. & \CIRCLE \\\hline
      Delete Temporary Files After Use & \textbf{Rule:} Temporary files are deleted after usage. This includes the correct usage of the standard library creating temporary files or explicitly deleting them after closing the file object. \textbf{Parameters}: None & \Circle \\\hline
      Delete Secrets after Usage & \textbf{Rule:} Secret data (and data derived from it) is explicitly deleted from memory after their usage (e.g., by calling \texttt{del}). \textbf{Parameters}: None & \Circle \\\hline
      No Log of Secrets & \textbf{Rule:} This requirement checks that secret data must not flow into a logging statement. \textbf{Parameters}: None & \CIRCLE \\\hline
      \rowcolor{lightgray} \multicolumn{3}{| c |}{ Secure Disk Encryption } \\\hline
      State-of-the-Art Disk Encryption Algorithm & \textbf{Rule:} State-of-the-art cryptographic algorithms and key lengths are used for the disk encryption operations. The definition "state-of-the-art" is based on recommendations from the German Federal Office for Information Security such as BSI TR-02102-1. \textbf{Parameters}: None & \leftturn \\\hline
      Key for Disk Encryption is Kept Secure & A key used for a disk encryption is not leaked through potentially leaking channels, is always retrieved from a secure key provider and is deleted after usage. \textbf{Parameters}: List of potentially leaking channels is based on existing operations, as well as specific http endpoint of \OpenStack{}'s secure key provider. & \Circle \\\hline
      Transport Encryption of Key & \textbf{Rule:} Key material which is exchanged between \OpenStack{} components is encrypted while in-transit. I.e., it checks that TLS is enforced by the \OpenStack{} components. \textbf{Parameters}: None & \CIRCLE \\\hline
      Key Accessible Only By Valid User & \textbf{Rule:} Key material is transmitted only through endpoints which enforce authentication. \textbf{Parameters}: None & \CIRCLE \\\hline
      \rowcolor{lightgray} \multicolumn{3}{| c |}{ Multi-Tenancy } \\\hline
      Use Keystone for Authentication & \textbf{Rule:} The \OpenStack{} component Keystone is configured in all components as the component providing the authentication methods. I.e., no other component is accepted. \textbf{Note:} The whole requirement is specific to \OpenStack{}. & \CIRCLE \\\hline
      Endpoints Must Have Authentication & \textbf{Rule}: All endpoints fulfilling a certain requirement have authentication enforced. \textbf{Parameters}: Limited to the components Cinder and Barbican and configure for which endpoints this requirements has to hold, i.e., we exclude publicly available endpoints from this. & \CIRCLE \\\hline
      Token-based Authentication & \textbf{Rule:} Token-based authentication methods are used for all endpoints requiring authentication. It further checks that the token received in the request is used for the decision, that keystone is configured as authentication provider and that the correct token is used. \textbf{Parameter}: We configure fernet and jwt as valid token providers and configure that authentication is required for non-public barbican and cinder endpoints. & \Square \\\hline
      Domain or Project used in Authorization Checks & The domain or project sent by the caller is used when authorizing a caller to perform a certain http request. It further checks that this domain or project is used in critical database accesses to prevent access to information which are not in the caller's domain. \textbf{Parameters:} The way in which the database access filters for the domain is configured specifically for \OpenStack{}. & \Square \\\hline
      No Data Flows to Globals in User Requests & Information sent in a user request are not stored in global variables since these may be visible between different user sessions. \textbf{Parameters:} None & \CIRCLE \\\hline
      Respond with Unauthorized for Other Domains & No data is leaked in error messages if users try to access information without being authorized. \textbf{Parameters:}  The exceptions which are allowed to be thrown are explicitly stated and a field which may contain sensitive information is tagged. 
      & \Circle \\\hline
    \end{tabular}
\end{table*}
}


To illustrate the effectiveness, we conducted a case study involving a large open-source software project: \OpenStack{}. We simulate a security evaluation process, which is loosely based on Common Criteria and which involves a set of \OpenStack{} components. Each of these components is developed by independent teams and interacts primarily through REST APIs. This modular and distributed architecture makes \OpenStack{} a large and complex system, which poses significant difficulties.

\subsection{Definition of Scope and TOE}

\OpenStack{} is an open-source cloud platform comprising numerous modular components, responsible for providing compute and storage resources. The specific TOE consists of the block storage service \textit{Cinder}, the key manager \textit{Barbican}, the container orchestrator \textit{Magnum}, the identity service \textit{Keystone} and the library managing secrets \textit{Castellan}. We further analyze the libraries \textit{oslo.context}, \textit{oslo.config}, and \textit{oslo.policy} which are used across all \OpenStack{} projects to manage the context of user requests, to access the configuration files, and to enforce access control policies respectively. 
The version of the analyzed components is 2024.2\footnote{Note that we exclude the test code from the analysis for all projects; for Cinder and Magnum, we also exclude the drivers.}. We formulate 14 security requirements on the software components and 7 requirements dealing with the supply chain ecosystem of \OpenStack{}. These software requirements are grouped into the aspects of \textit{secure disk encryption}, \textit{multi-tenancy}, \textit{general requirements}. Table \ref{tab:results} shows an overview of the requirements targeting the software product. The complete catalog of requirements and their queries can also be found on our project website\footnote{\url{https://github.com/Fraunhofer-AISEC/codyze-evaluator/tree/v1.2.1/codyze-query-catalog/src/main/kotlin/de/fraunhofer/aisec/codyze/queries}}.

\subsection{Translate Requirements to Queries}
\label{sec:OSPasses}

We developed a set of 20 generalized queries, as well as \OpenStack{}-specific parametrization thereof. The parameters identify endpoints based on their URL, or use case-specific data leakage options, among others. 
We defined tagging logic in an \OpenStack{}-specific profile, to identify calls which retrieve secret data, such as key material, which function calls result in databases are access, how authentication is implemented by \OpenStack{}'s component keystone, and how the domain of certain operations is scoped with \OpenStack{}'s policy enforcement engine \textit{oslo.policy}. 
We leverage \texttt{HttpEndpoint}/\texttt{HttpRequest} concepts to represent the \OpenStack{} API endpoints as well as calls and provide passes to fill the concepts for the frameworks WSGI and Pecan. These passes are not specific to \OpenStack{} and can be re-used.

We further parse the annotations and registrations of authentication and authorization providers which safeguard the HTTP endpoints. This implementation is specific to \OpenStack{} and therefore cannot directly be migrated to other systems. 
Besides the authentication, \OpenStack{} allows fine-grained configuration of their authorization policies in their custom policy language provided by the library \texttt{oslo.policy}. We parse these statements and follow their data flows to a sink to assess their usage on runtime.
To represent \OpenStack{} configuration files, we contributed an INI file frontend to the cpg project. This allows us to connect the information in the configuration files to their usage in code. For this task, we implemented an \OpenStack{}-specific pass which identifies the usage of the configuration (via \OpenStack{}'s own library \texttt{oslo.config}) in the code and connects the calls to functions or the access to dictionaries with the values kept in the respective configuration files. We further extended the CPG's capabilities of evaluating values of expressions to take these configurations into account. With this information, we are able to exclude paths which are not reachable for a specific configuration from the analysis.

\definecolor{nodecolor}{RGB}{0,102,204}      
\definecolor{kwdcolor}{RGB}{102,51,153}      

\lstset{
  basicstyle=\ttfamily\small,
  columns=flexible,
  keepspaces=true,
  breaklines=true,
  emph={OpenFile,DeleteFile},                 
  emphstyle=\color{nodecolor}\bfseries,
  emph={[2]allExtended,executionPath,Must,Interprocedural,Forward}, 
  emphstyle=[2]{\color{kwdcolor}\bfseries},   
  language=C,
}

\begin{lstlisting}[language=c, caption={A query that is fulfilled, if (and only if) all execution paths from all \texttt{OpenFile} operation nodes, who open a temporary file, end up in a \texttt{DeleteFile} operation (for the same file).}, label=lst:query]
return allExtended<OpenFile>(sel = { it.file.isTempFile == FileTempFileStatus.TEMP_FILE }) { open -> 
  executionPath(
    startNode = open,
    direction = Forward(GraphToFollow.EOG),
    type = Must, scope = Interprocedural(),
  ) {it is DeleteFile && open.file==it.file} }
\end{lstlisting}

As \OpenStack{} uses a plugin system which dynamically loads and executes security-related code, we use custom \textit{Concepts} and \textit{Operations}, as well as passes to load libraries based on the configuration and resolve the dynamically loaded symbols for method calls and references to variables. The respective pass is tailored to \OpenStack{}'s stevedore library; the concepts however, are generalized. 
Furthermore, we used concept nodes related to cryptography and its application to disk encryption, access to databases, memory management, access to and deletion of secret or sensitive data, logging, and file access (see Section~\ref{sec:concepts}). We chose these categories for two reasons: First, misusing the underlying libraries occurs frequently and has led to several weaknesses in the past. Second, they are explicitly listed in \OpenStack{}'s security best practices for their developers and thus allow our case study to evaluate if the developers violate these best practices. Listing~\ref{lst:query} shows an example query using the  concepts and operations nodes to check whether temporary files are deleted after use.



\subsection{Iterative Evaluation and Manual Assessment}

The iterative evaluation process involves a human evaluator. In particular, we manually assessed the security of the ecosystem, evaluated if assumptions hold in a specific code location, and suppressed false-positive findings. These manual assessments are considered in subsequent evaluation runs of \toolname{}.

\subsubsection{Ecosystem security}
We developed several guidelines on the development ecosystem of \OpenStack{}, i.e., we assessed known vulnerabilities (exemplified), continuous maintenance procedures,  CI best practices, continuous testing procedures, CI/CD security,  contribution and review processes as well as build risks. An excerpt of the findings for the component \textit{Nova} (in version 2024.2) is summarized in Table \ref{tab:eco_assessment}.
Overall, it can be summarized that most assessment criteria are fulfilled. Criteria that are not fulfilled include missing usage of fuzzing and SAST tools, some missing branch protection mechanisms, as well as lacking contributor properties (e.g. regarding contributor diversity).

\subsubsection{Assumptions management}
The assumptions made during the analysis are displayed to the evaluator in a web UI for the individual \texttt{QueryTree} objects together with its context information. We used the web UI to identify the assumptions affecting the results of our results. The majority of assumptions affecting our results stem from two sources: First, the inference of nodes and second, ambiguities in the code. We decided to accept these assumptions without detailed analysis of each of their occurrences as they are more relevant in incomplete source code, which is not the case.

{
\footnotesize
\renewcommand{\arraystretch}{0.95} 
\setlength{\tabcolsep}{2.5pt} 
\begin{table*}[h!]
    \centering
    \caption{Ecosystem guidelines assessment for Nova 2024.2 (\Circle~= Not Fulfilled
\LEFTcircle = Partially Fulfilled
\CIRCLE~= Fulfilled)}
    \label{tab:eco_assessment}    
    \begin{tabular}{|p{0.3\textwidth}|p{0.66\textwidth}|>{\centering\arraybackslash}p{0.04\textwidth}|}
        \hline
        \textbf{Guideline / Criteria} & \textbf{Result} & \textbf{St.} \\
        \hline
        G1: Checking Known Vulnerabilities & A search for OpenStack vulnerabilities in the nova package results in various potential vulnerabilities. One listed vulnerability, for example, is CVE-2022-47951 which shows that the vulnerability has been fixed. Also, the vulnerability does not affect the 2024.2 release. One OSSA (2024-002) has been released which affects Nova in the 2024.2 release; a patch, however, has been released. & \CIRCLE \\ 
        \hline
        G2: Checking Continu-\newline ous Maintenance: Dependency update tool & The OpenStack proposal bot is in active use. & \CIRCLE \\ 
        \hline
        G2: Checking Continu-\newline ous Maintenance: Security policy & The OpenStack projects have a common security policy, including information on vulnerability management, defined. & \CIRCLE \\ 
        \hline
        G2: Checking Continu-\newline ous Maintenance: License & All OpenStack projects have a license defined. & \CIRCLE \\ 
        \hline
        G3: Checking CII Best Practices & OpenStack has the *passing* batch. However, looking at the gold level, some security-related criteria are not fulfilled. & \Circle \\ 
        \hline
        G4: Checking Continuous Testing: CI tests & The individual checks for the opendev repository, repository template, zuul.yaml, zuul job definitions, check and gate pipelines, tox.ini file, the test directory, and gerrit 'verified' and 'workflow' parts were successful. & \CIRCLE \\ 
        \hline
        G4: Checking Continuous Testing: Fuzzing & CI files (such as the Nova CI file) do not indicate a usage of fuzzing tools in the pipeline. Also, the security guide does not mention fuzzing tools & \Circle \\ 
        \hline
        G4: Checking Continuous Testing: SAST & The OpenStack documentation or CI does not stipulate SAST usage. & \Circle \\ 
        \hline
        G5: Checking CI/CD Security: Gerrit settings & Project is listed, config exists, access rights are correct, and review and workflow configs are proper. & \CIRCLE \\ 
        \hline
        G5: Checking CI/CD Security: Branch protection & Code must be approved by at least one core-reviewer and code must pass automated gate tests and automated testcases. These protections account to tier 4 (of 5) of the OSSF criteria. & \LEFTcircle \\ 
        \hline
        G5: Checking CI/CD Security: Dangerous workflows & Project is listed correctly and pipeline definition has not submit: true field. & \CIRCLE \\ 
        \hline
        G5: Checking CI/CD Security: Token permissions & See dangerous workflows results. & \CIRCLE \\ 
        \hline
        G6: Checking Code Contributions and Reviews: Code review & Code changes are reviewed by humans with +2 votes. & \CIRCLE \\ 
        \hline
        G6: Checking Code Contributions and Reviews: Contributors & 12 contributors, 6 companies in commits, 6 do not merge votings, 2.6:1 Filed-to-Resolved-Bugs ratio, 5 abandoned change requests, 45 reviewers, 18 companies in reviews, most top contributors have been active in the last 12 months, all contributions peer reviewed. & \LEFTcircle \\ 
        \hline
        G7: Checking Build Risks: Binary artifacts & No binary artifacts found. & \CIRCLE \\ 
        \hline
        G7: Checking Build Risks: Pinned dependencies & Only minimum version numbers are defined for each dependency. & \LEFTcircle \\ 
        \hline
        G7: Checking Build Risks: Packaging & Project can be found on PyPi. & \CIRCLE \\ 
        \hline
        G7: Checking Build Risks: Signed releases & Releases are signed but the signatures do not seem to be visible on the releases page. & \LEFTcircle \\ 
        \hline
    \end{tabular}
\end{table*}
}

Two assumptions relate to disk encryption algorithm and the key length and claim that these are set appropriately. 
We cannot verify these assumptions because values are read from a database on runtime.
One more verdict depends on a complete list of all endpoints which do not require authentication. As there is no such list available, we could not verify this assumption. In a real-world scenario, this information could be delivered by the developers.
The last assumption requires us to assess if data flows exist between an endpoint allowing a database access and the actual access of the database. However, due to the highly complex invocation routine, we decided that we could not decide if this assumption holds and would again need additional information from the developers.
Overall, we accepted or rejected 28 assumptions based on their identifiers and wrote one matching-based acceptance rule.

\subsubsection{Suppression of findings}
Furthermore, we manually assessed the effects of the findings and found that, in some cases, our requirements were too strict and had to be suppressed. Overall, we wrote four matching-based suppression rules and one query tree is overwritten by its identifier.
There are furthermore two cases where secrets are returned by an endpoint and can therefore not be deleted from memory.
Other suppressions address that keys flow into functions which may leak values outside the context of the \OpenStack{} instance. In our case, this affects the function \texttt{execute} as a key for which can run arbitrary code, and is used to perform the disk encryption. The second case is the storage of keys in a file to exchange the data with other components. As it is a desired and documented feature, we accept this finding.
One database access is explicitly documented to be available for all projects, also those outside the user’s domain and thus does not need any filtering based on the project or domain identifier.
One requirement checks that the key used for disk encryption originates from a secure key provider endpoint. As this node is, however, tagged with multiple concept nodes, the data flow graph splits up and incorrectly leads to the other nodes as well.
Lastly, we suppressed a finding about a temporary file not being deleted. This finding yields from an insufficient handling of methods executed as part of Python's management for objects by the CPG library.

\subsection{Final Evaluation Results}

Overall, we identified several violations to the best practices and design patterns which should be implemented by \OpenStack{}. We disclosed the details of the findings to the \OpenStack{} team; the discussion has since been de-classified by the \OpenStack{} team\footnote{\url{https://bugs.launchpad.net/cinder/+bug/2120842}, \url{https://bugs.launchpad.net/cinder/+bug/2120844}}.

Contrary to project best practices, there is one case where a temporary file is not deleted automatically but the code indicates that the temporary file is in fact used as an intermediate step to create a non-temporary file. With this in mind, the deletion is obviously not necessary or even possible.
Another violation is the storage of private keys in files by \textit{Magnum} which are, however, protected with the file permissions \texttt{0o600}, such that a proper configuration of the system, i.e., only \textit{Magnum} is running with this user's privileges, mitigates the risk of leaking the keys. The same requirement states that key material should be explicitly removed from memory, e.g. by deleting or overwriting the memory region, which is missing in one location of the code. As the value is only stored in a local variable, the risk of this finding is low as Python will eventually clear the memory by its internal memory management. However, this issue increases the time window for a potential attack on accessing the key in-memory.
One query analyzes if each authentication decision considers the authentication token sent by the user in a HTTP request. We found several violating paths where the response header is used instead or where the request's token does not lead into the authentication decision's parameter for the token.

The last violation against the requirements occurs because several read-accesses to the database do not include a filter if the user operates with the \texttt{domain\_id} or \texttt{project\_id} which is allowed to access an entry in the database. This means that the user could be potentially possible to access entries without authorization and outside of her ``domain''. As there are several layers of indirection and various wrappers around the actual database call, it was not possible to assess manually if these are actual violations or if a check is enforced in another part of the code. In a real evaluation, this would require additional evidence from the developers.

\subsection{Performance}

The given configuration consists of 847 python files, consisting of $101,722$ lines of code. Our prototype finishes an analysis run on an Apple MacBook Pro with an Apple M1 Pro chip and 32 GB of RAM within 172 seconds. Out of these, generating the CPG took 131 seconds, and evaluating the queries finished within 41 seconds. Overall, this can save considerable amounts of time compared to manual analysis.

\section{Discussion}

This section includes as a discussion whether and to which degree \toolname{} fulfills the requirements and design goals postulated in Section~\ref{sec:goals} and lists current limitations.

\subsection{Fulfillment of Requirements}

\paragraph{Whole System Analysis (RQ1)} Our approach models interactions across components by connecting the interfaces, such as program/library entry points, with Concepts and Operations. In the case of \OpenStack{}, these are HTTP APIs and calls, which we cover; if other protocols are used, \toolname{} can be extended for these protocols, adding respective Concepts, Operations and passes. Furthermore, \toolname{} has the ability to include code which is dynamically loaded based on the configuration in the analysis. Lastly, we also take the supply chain through an extensive list of ecosystem guidelines. Overall, this allows for an analysis across software modules and is transparent to the queries and their evaluation.

\paragraph{Efficiency (RQ2)} \toolname{} aims to provide a high automation of the analysis by applying static analysis. The analysis steps can be configured to provide faster results but with increased approximations -- and thus less accurate results. This enables a more efficient analysis compared to a completely manual analysis with a comparable analysis depth. Our example analysis showed that we are able to analyze large and complex applications on commodity hardware within a reasonable time. This indicates a significantly improved efficiency compared to a purely manual evaluation process. It should be noted that the first assessment of a target may require extending the catalog of queries, passes, and Concepts and Operations. Once this initial technical preparation has been conducted, subsequent evaluations should only require minor updates unless the TOE has significant changes in its overall architecture or replaces wide parts of its libraries or other dependencies implementing security-critical features. By using and contributing to the re-usable and generalized open-source catalogs and passes, however, this risk can be reduced.

\paragraph{Reproducibility and Traceability (RQ3)} The CPG library itself uses static analysis techniques which are designed to emit reproducible results. The manual assessments feature extensive documentation on how to retrieve and evaluate the required data to reduce the randomness in the decision-making process.
All automatically computed results contain the full chain of reasoning, code locations, and assumptions which have been evaluated to conclude the result. An evaluator can explore each step of \toolname{}'s reasoning, which makes the results understandable and traceable.

\paragraph{Generalizability and Customizability (RQ4)} The CPG library supports multiple programming languages and can be extended by custom language frontends and passes. This allows generalizing the approach and tool to other products and use cases. Most importantly, the queries provided by the initial version of \toolname{} are written in a way which is mostly independent of the TOE and receive TOE-specific parameters.  Using \textit{Concepts}, a generalization can be achieved by either adding them programmatically via passes or adding them manually. As this implies additional effort, it provides a trade-off between effort and generalizability. Our extensions are designed in a modular way which allows customizing each step of the analysis and extending it to new use cases. If certain steps cannot be automatically assessed or would require too much development effort, the manual assessment provides another option to customize our methodology to a specific use case and evaluation process.

\subsection{Limitations}
Certain aspects of an open-source project's security posture, particularly those related to its surrounding ecosystem, cannot be fully evaluated through automated queries. Although the proposed method automates much of the evaluation based on defined requirements, factors such as CI/CD integrity or maintenance practices require contextual interpretation. Currently, the ecosystem analysis is conducted in parallel to the code analysis instead of being deeply integrated with it, but it nonetheless provides a valuable additional perspective. Since a healthy and active ecosystem significantly contributes to a long-term resilience against emerging threats, we consider its inclusion a vital part of the security evaluation.

Although the tool enables significant automation, the setup and refinement involve considerable manual effort. This includes the definition of relevant Concepts, tagging logic, and query configuration tailored to the context of the given project. However, this effort results in a reusable configuration that supports consistent evaluations over time while preserving traceability of the analysis process. Another limitation is that the correctness of the results depends on the implementation of the tool. Bugs in the passes or queries can lead to incorrect outcomes, such as false negatives or undetected findings.

\section{Related Work} 


\subsection{Certification Compliance Checking}
Several approaches have been proposed to support the verification of security compliance. Bicaku et al. \cite{bicaku2022security} propose methods for security standard compliance verification in distributed system landscapes based on measurable indicators from security standards, while others validate security mechanisms for browser environments \cite{veronese2023webspec}. Additional approaches target compliance evaluation in regulated domains such as healthcare or cloud services \cite{amantea2021semi}, \cite{ullah2013towards}. Other work explores adaptive compliance workflows \cite{garcia2016towards}, integrates compliance requirements into configuration files \cite{caracciolo2023policy}, or applies formal verification tools originally designed for detecting safety violations in C programs \cite{henzinger2003software}, \cite{ivanvcic2005f}. However, these approaches often focus on narrow domains or lack practical integration into evaluation workflows. In contrast, our approach offers a generalizable and integrative method through a combination of static analysis and manual validation.

\subsection{Human-in-the-Loop (HITL) in Security}

In software validation, the need for humans to assist proof systems was recognized early~\cite{Good1975}. In recent years, research has increasingly incorporated iterative user feedback to evaluate and refine the results of automated analysis tools. In alarm triage, analysis results are filtered and prioritized, and user feedback on the correctness of individual alarms iteratively reshapes this prioritization. Although the refinement often operates on a probabilistic model~\cite{Raghothaman2018, Chen20211, Kim2022}, user input can also improve active-learning classifiers~\cite{Liu2023}. For taint analysis, automated identification of sources and sinks still benefits from manual expertise. That expertise can be supplied up front to guide the inference process~\cite{Chibotaru2019, Wang2022}, or it can be used to review tool outputs and feed corrections back into the analysis in a true HITL process~\cite{Dutta2021, Chiang2024}. Work on API misuse detection and rule specification similarly exploits iterative feedback, whether for validating misuse warnings~\cite{Li2021} or for generating usage rules themselves~\cite{Gulami2022}. SURF~\cite{Kang2024} extends this idea with interactive feature selection for code-pattern inference, letting users explore ``what-if'' scenarios and see their impact immediately. Our approach not only re-evaluates all stated requirements whenever a manual requirement is edited; it also does so when the user changes an assumption’s status. While \toolname{} embodies these HITL re-evaluation capabilities, it also recognizes that some parts of the security-evaluation process cannot be automated and therefore embeds such manual considerations directly into the logical circuit of requirements.

\subsection{\OpenStack{} Security Analysis}

Several works have examined the security of \OpenStack{}, focusing on known vulnerabilities \cite{elia2017analysis, ristov2014security} or proposing frameworks for certification and compliance \cite{anisetti2015toward, anisetti2017security}. Elia et al. \cite{elia2017analysis} provide a systematic analysis of confirmed CVEs in core components, identifying issues such as denial-of-service vulnerabilities and information leaks. Ristov et al. \cite{ristov2014security} evaluate a deployed \OpenStack{} instance using vulnerability scanners, but provide limited insight into code-level causes. Other studies analyze review practices in the development community and provide insights into the \OpenStack{} ecosystem's handling of security defects \cite{yu2023security}, explore modular security analysis using universal composability security models \cite{hogan2019universally}, propose network-level protection mechanisms \cite{krishnan2023openstackdp}, or conduct failure propagation using fault injection \cite{cotroneo2019bad}. While these efforts offer valuable insights, they tend to focus on isolated aspects of the system or rely primarily on external testing. A comprehensive approach for code-level security analysis that reflects the modular and distributed nature of \OpenStack{}, and covers also its ecosystem, remains absent. Related work focuses on vulnerability assessment in specific projects or on completely automated solutions rather than meaningfully combining automatic and manual evaluation.

\section{Conclusions}
Assessing the security posture of large-scale software projects, like \OpenStack{}, is challenging due to its size, the complexity of the individual components' interactions, and its surrounding supply chain ecosystem. While existing approaches have mostly targeted the automated assessment of isolated security aspects, in this paper, we have proposed an approach that meaningfully integrates human expertise and automated code analysis. To that end, we have developed a workflow that guides an evaluation process from high-level requirements to precise security statements which are traceable and provide an information-rich decision basis. Our approach is also more comprehensive than existing ones since we integrate both code-level security and ecosystem factors. 
In future work, we plan to evaluate our approach on larger use cases with industry partners and improve the method based on the practical experience. Also, we plan to increase the number of reusable queries in the query catalog. Furthermore, we want to increase the automation level of ecosystem checks to integrate them more into the workflow.

\bibliographystyle{unsrt}
\bibliography{references.bib}

@string{oakland = {IEEE S\&P}}

@string{esem    = {ACM/IEEE International Symposium on Empirical Software Engineering and Measurement (ESEM)}}

@string{qce     = {IEEE QCE}}

@string{cloud   = {IEEE CLOUD}}

@string{isc     = {Information Security Conference (ISC)}}

@string{edcc    = {European Dependable Computing Conference (EDCC)}}

@string{fse     = {European Software Engineering Conference (ESEC) / Symposium on the Foundations of Software Engineering (FSE)}}

@string{cav = {Computer Aided Verification (CAV)}}

@string{pldi = {ACM SIGPLAN Conference on Programming Language Design and Implementation (PLDI)}}

@string{ase = {IEEE/ACM International Conference on Automated Software Engineering (ASE)}}

@string{icse = {EEE/ACM International Conference on Software Engineering (ICSE)}}

@string{aisec = {ACM Workshop on Artificial Intelligence and Security (AISec)}}

@inproceedings{keirsgieter2020graft,
  author = {Keirsgieter, Wim and Visser, Willem},
  title = {Graft: Static Analysis of Java Bytecode with Graph Databases},
  year = {2020},
  booktitle = {Conference of the South African Institute of Computer Scientists and Information Technologists}
}

@inproceedings{xiaomeng2018cpgva,
  author={Xiaomeng, Wang and Tao, Zhang and Runpu, Wu and Wei, Xin and Changyu, Hou},
  booktitle={International Conference on Advanced Infocomm Technology},
  title={CPGVA: Code Property Graph based Vulnerability Analysis by Deep Learning},
  year={2018}
}

@inproceedings{ganz2021,
author = {Ganz, Tom and H\"{a}rterich, Martin and Warnecke, Alexander and Rieck, Konrad},
title = {Explaining Graph Neural Networks for Vulnerability Discovery},
year = {2021},
booktitle = aisec
}

@inproceedings{kaul2023a,
  author={Maximilian Kaul and Alexander K\"uchler and Christian Banse},
  title={{A Uniform Representation of Classical and Quantum Source Code for Static Code Analysis}},
  year={2023},
  booktitle=qce
}

@misc{weiss2022languageindependent,
  title={A Language-Independent Analysis Platform for Source Code},
  author={Konrad Weiss and Christian Banse},
  year={2022},              
  eprint={2203.08424},    
  archivePrefix={arXiv},
  primaryClass={cs.CR}
}

@inproceedings{banse2021cloud,
  author={Banse, Christian and Kunz, Immanuel and Schneider, Angelika and Weiss, Konrad},
  booktitle=cloud,
  title={Cloud Property Graph: Connecting Cloud Security Assessments with Static Code Analysis},
  year={2021}
}

@inproceedings{kuechler2022representing,
  author={Alexander K\"uchler and Christian Banse},
  title={{Representing LLVM-IR in a Code Property Graph}},
  year={2022},
  booktitle=isc
}

@inproceedings{yamaguchi2014modeling,
  title={Modeling and discovering vulnerabilities with code property graphs},
  author={Yamaguchi, Fabian and Golde, Nico and Arp, Daniel and Rieck, Konrad},
  booktitle=oakland,
  year={2014}
}

@inproceedings{elia2017analysis,
  title={An analysis of openstack vulnerabilities},
  author={Elia, Ivano Alessandro and Antunes, Nuno and Laranjeiro, Nuno and Vieira, Marco},
  booktitle=edcc,
  year={2017},
}

@inproceedings{anisetti2017security,
  title={A security benchmark for openstack},
  author={Anisetti, Marco and Ardagna, Claudio A and Damiani, Ernesto and Gaudenzi, Filippo},
  booktitle=cloud,
  year={2017}
}

@inproceedings{hogan2019universally,
  title={On the universally composable security of openstack},
  author={Hogan, Kyle and Maleki, Hoda and Rahaeimehr, Reza and Canetti, Ran and Van Dijk, Marten and Hennessey, Jason and Varia, Mayank and Zhang, Haibin},
  booktitle={IEEE Cybersecurity Development (SecDev)},
  year={2019}
}

@inproceedings{ristov2014security,
  title={Security vulnerability assessment of openstack cloud},
  author={Ristov, Sasko and Gusev, Marjan and Donevski, Aleksandar},
  booktitle={International Conference on Computational Intelligence, Communication Systems and Networks},
  year={2014}
}

@inproceedings{yu2023security,
  title={Security Defect Detection via Code Review: A Study of the OpenStack and Qt Communities},
  author={Yu, Jiaxin and Fu, Liming and Liang, Peng and Tahir, Amjed and Shahin, Mojtaba},
  booktitle=esem,
  year={2023}
}

@article{krishnan2023openstackdp,
  title={OpenStackDP: a scalable network security framework for SDN-based OpenStack cloud infrastructure},
  author={Krishnan, Prabhakar and Jain, Kurunandan and Aldweesh, Amjad and Prabu, P and Buyya, Rajkumar},
  journal={Journal of Cloud Computing},
  volume={12},
  year={2023},
  publisher={Springer}
}

@inproceedings{cotroneo2019bad,
  title={How bad can a bug get? an empirical analysis of software failures in the openstack cloud computing platform},
  author={Cotroneo, Domenico and De Simone, Luigi and Liguori, Pietro and Natella, Roberto and Bidokhti, Nematollah},
  booktitle=fse,
  year={2019}
}

@inproceedings{anisetti2015toward,
  title={Toward security and performance certification of open stack},
  author={Anisetti, Marco and Ardagna, Claudio A and Damiani, Ernesto and Gaudenzi, Filippo and Veca, Roberto},
  booktitle=cloud,
  year={2015}
}

@article{bicaku2022security,
  author={Bicaku, Ani and Zsilak, Mario and Theiler, Peter and Tauber, Markus and Delsing, Jerker},
  journal={IEEE Systems Journal}, 
  title={Security Standard Compliance Verification in System of Systems}, 
  year={2022},
  volume={16},
  number={2},
  pages={2195--2205},
  doi={10.1109/JSYST.2021.3064196}
}

@inproceedings{veronese2023webspec,
  author = { Veronese, Lorenzo and Farinier, Benjamin and Bernardo, Pedro and Tempesta, Mauro and Squarcina, Marco and Maffei, Matteo },
  booktitle = oakland,
  title = {{ WebSpec: Towards Machine-Checked Analysis of Browser Security Mechanisms }},
  year = {2023}
}

@inproceedings{amantea2021semi,
  author={Amantea, Ilaria Angela and Robaldo, Livio and Sulis, Emilio and Boella, Guido and Governatori, Guido},
  booktitle={International Enterprise Distributed Object Computing Workshop}, 
  title={Semi-automated checking for regulatory compliance in e-Health}, 
  year={2021}
}

@inproceedings{ullah2013towards,
  author={Ullah, Kazi Wali and Ahmed, Abu Shohel and Ylitalo, Jukka},
  booktitle={International Conference on Trust, Security and Privacy in Computing and Communications (TrustCom)},
  title={Towards Building an Automated Security Compliance Tool for the Cloud}, 
  year={2013}
}

@inproceedings{garcia2016towards,
author = {Garc\'{\i}a-Gal\'{a}n, Jes\'{u}s and Pasquale, Liliana and Grispos, George and Nuseibeh, Bashar},
title = {Towards adaptive compliance},
year = {2016},
booktitle = {International Symposium on Software Engineering for Adaptive and Self-Managing Systems (SEAMS)},
}

@mastersthesis{caracciolo2023policy,
    author = {Mattia Caracciolo},
    title = {Policy as Code, how to automate cloud compliance verification with open-source tools},
    school = {Politecnico di Torino},
    year = {2023}
}

@inproceedings{henzinger2003software,
  title={Software verification with BLAST},
  author={Henzinger, Thomas A and Jhala, Ranjit and Majumdar, Rupak and Sutre, Gregoire},
  booktitle={Model Checking Software: International SPIN Workshop},
  year={2003},
  organization={Springer}
}

@inproceedings{ivanvcic2005f,
  title={F-Soft: Software verification platform},
  author={Ivan{\v{c}}i{\'c}, Franjo and Yang, Zijiang and Ganai, Malay K and Gupta, Aarti and Shlyakhter, Ilya and Ashar, Pranav},
  booktitle=cav,
  year={2005},
  organization={Springer}
}

@inproceedings{Good1975,
  author = {Good, Donald I. and London, Ralph L. and Bledsoe, W. W.},
  title = {An interactive program verification system},
  year = {1975},
  booktitle = {Proceedings of the International Conference on Reliable Software},
}

@inproceedings{Raghothaman2018,
  author = {Mukund Raghothaman and S. Kulkarni and K. Heo and M. Naik},
  title = {User-guided program reasoning using Bayesian inference},
  booktitle = pldi,
  year = {2018}
}

@inproceedings{Liu2023,
  author = {Pengcheng Liu and Yifei Lu and Wenhua Yang and Minxue Pan},
  title = {VALAR: Streamlining Alarm Ranking in Static Analysis with Value-Flow Assisted Active Learning},
  booktitle = ase,
  year = {2023}
}

@inproceedings{Chen20211,
  author = {Tianyi Chen and K. Heo and Mukund Raghothaman},
  title = {Boosting static analysis accuracy with instrumented test executions},
  booktitle = fse,
  year = {2021}
}

@inproceedings{Dutta2021,
  author = {Saikat Dutta and D. Garbervetsky and Shuvendu K. Lahiri and Max Schäfer},
  title = {InspectJS: Leveraging Code Similarity and User-Feedback for Effective Taint Specification Inference for JavaScript},
  booktitle = {IEEE/ACM International Conference on Software Engineering: Software Engineering in Practice (ICSE-SEIP)},
  year = {2021},
}

@inproceedings{Chibotaru2019,
  author = {Victor Chibotaru and Benjamin Bichsel and Veselin Raychev and Martin T. Vechev},
  title = {Scalable taint specification inference with big code},
  booktitle = pldi,
  year = {2019}
}

@inproceedings{Chiang2024,
  author = {Wen-Hao Chiang and Peixuan Li and Qiang Zhou and Subarno Banerjee and Martin Schaef and Yingjun Lyu and Hoan Nguyen and Omer Tripp},
  title = {Inference for Ever-Changing Policy of Taint Analysis},
  booktitle = {IEEE/ACM International Conference on Software Engineering: Software Engineering in Practice (ICSE-SEIP)},
  year = {2024}
}

@inproceedings{Wang2022,
  author = {Pingyan Wang and Shaoying Liu and A. Liu and Wen Jiang},
  title = {Detecting Security Vulnerabilities with Vulnerability Nets},
  booktitle = {International Conference on Software Quality, Reliability, and Security Companion (QRS-C)},
  year = {2022}
}

@inproceedings{Li2021,
  author = {Ziyang Li and A. Machiry and Binghong Chen and M. Naik and Ke Wang and Le Song},
  title = {ARBITRAR: User-Guided API Misuse Detection},
  booktitle = oakland,
  year = {2021}
}

@inproceedings{Gulami2022,
author = {Gulami, Mansur and Kumar Jha, Ajay and Nadi, Sarah and Ali, Karim and Chang, Yee-Kang and Jiang, Emily},
title = {A Human-in-the-loop Approach to Generate Annotation Usage Rules},
year = {2022},
booktitle = {International Conference on Computer Science and Software Engineering}
}

@inproceedings{Kim2022,
  author = {Hyunsu Kim and Mukund Raghothaman and K. Heo},
  title = {Learning Probabilistic Models for Static Analysis Alarms},
  booktitle = icse,
  year = {2022}
}

@inproceedings{Kang2024,
  author = {Hong Jin Kang and Kevin Wang and Miryung Kim},
  title = {Scaling Code Pattern Inference with Interactive What-If Analysis},
  booktitle = icse,
  year = {2024},
}

\end{document}